\documentclass[aps,prl,twocolumn,superscriptaddress,amsmath,amssymb,floatfix]{revtex4-2}
\usepackage{graphicx}
\usepackage{booktabs}
\usepackage{bm}
\usepackage[dvipsnames,svgnames,x11names]{xcolor}
\usepackage[colorlinks=true,linkcolor=blue!60!black,citecolor=blue!60!black,urlcolor=blue!60!black]{hyperref}
\usepackage{orcidlink}

\newcommand{\figpanel}[2]{\hyperref[#1]{\ref*{#1}(#2)}}

\begin{document}

\title{Coherent Floquet Sorting of Fock States}

\author{Borhan Ahmadi\orcidlink{0000-0002-2787-9321}}
\affiliation{International Centre for Theory of Quantum Technologies, University of Gda\'nsk, ul. prof. Marii Janion 4, 80-309 Gda\'nsk, Poland}

\author{Lei Du \orcidlink{0000-0003-0641-440X}}
\email{lei.du@chalmers.se}
\affiliation{Department of Microtechnology and Nanoscience (MC2), Chalmers University of Technology, 412 96 Gothenburg, Sweden}

\author{Shabir Barzanjeh}
\email{shabir.barzanjeh@ucalgary.ca}
\affiliation{Department of Physics and Astronomy, University of Calgary, Calgary, Alberta T2N 1N4, Canada}

\date{\today}

\begin{abstract}
Strongly interacting bosons on a site tunnel as bound clusters whose intersite energy change scales with particle number. Since a periodic drive exchanges only integer quanta, fractional resonances give different particle-number sectors distinct effective transport networks. Here we show that this mechanism coherently converts photon number into position in a driven ring of Kerr resonators. Offsetting two bonds by half a drive quantum makes them resonant for bound pairs but not for single photons or triplets. Starting from one site, single photons move to a second site, bound pairs are steered to a third by a tunable synthetic flux, and triplets remain localized. All three reach their targets with probabilities above 0.95, versus at most 0.131 for a single-input passive linear network. Without dissipation, any superposition of up to three photons is mapped with fidelity above 0.95, and the average fidelity reaches 0.88 under typical superconducting-circuit dissipation. Once sorted, each Fock component can be addressed locally without an ancilla, enabling single-shot readout of zero to three photons, approximate number-selective phase gates via local phase shifts and reverse transfer, and entanglement between separate sites. This mechanism applies broadly to driven Bose-Hubbard systems, including superconducting circuits and ultracold atoms.
\end{abstract}

\maketitle

Quantum information in bosonic modes is often encoded in superpositions of Fock states~\cite{Blais2021,Joshi2021}. Experiments have reached quantum error correction beyond the break-even point~\cite{Sivak2023,Ni2023,Brock2025} and prepared Fock states of up to a hundred photons~\cite{Deng2024}. The Fock components of such a superposition share one mode, so acting on one of them usually requires an auxiliary nonlinear element, such as a dispersively coupled qubit for number-resolved measurements~\cite{Essig2021,Dassonneville2020} and number-selective phase gates~\cite{Heeres2015,Kudra2022}. Detectors that register only the presence of particles, including most itinerant microwave photon detectors~\cite{Lescanne2020,Albertinale2021,Balembois2025} and site-resolved imaging of quantum gases~\cite{Gross2021}, cannot resolve their number. An alternative is to convert particle number into position, so that a local operation or detector addresses one component while the coherence between the components is preserved. This idea has been pursued for propagating light, through proposals based on chiral waveguide emitters~\cite{Yang2022}, observations of emitter-mediated photon-photon interactions~\cite{LeJeannic2022}, and an on-chip separation of the one- and two-photon components of an optical pulse~\cite{Nielsen2026}. Sorting the components of a stored state, coherently and at a common time, requires transport that itself depends on particle number.
\begin{figure}[t]
\includegraphics[width=\linewidth]{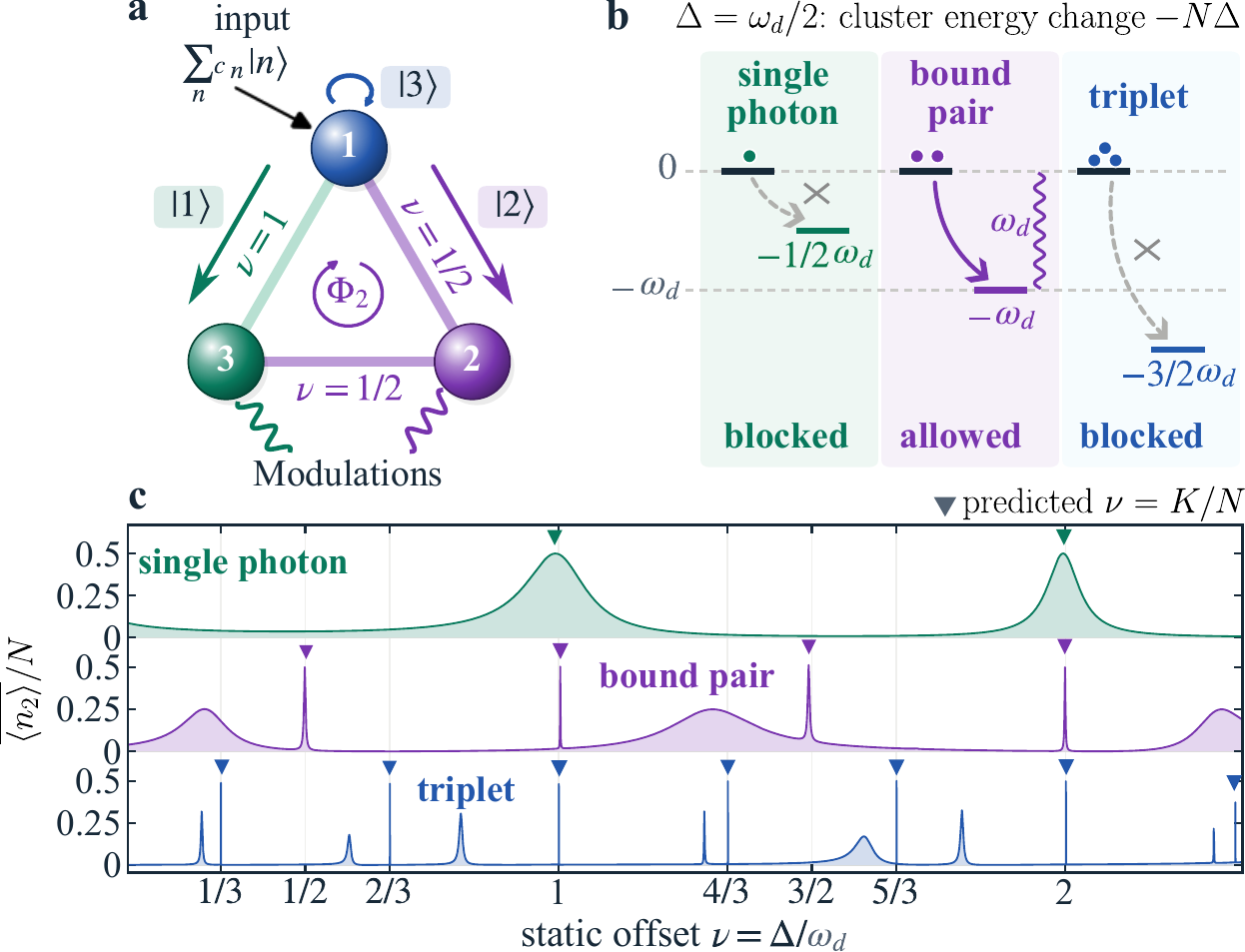}
\caption{Photon-number-dependent Floquet tunneling. (a) Driven three-site Kerr ring with one integer bond ($\nu=1$, gray) and two half-integer bonds ($\nu=1/2$, purple), which routes single photons to site 3 and bound pairs to site 2 while triplets remain at site 1. (b) Resonance condition for the transfer of an $N$-photon cluster at $\Delta=\epsilon_1-\epsilon_2=\omega_d/2$, shown for $N=1,2,3$. (c) Long-time stroboscopic mean transferred fraction $\overline{\langle n_2\rangle}/N$ versus $\nu=(\epsilon_1-\epsilon_2)/\omega_d$ for $N$ photons initially at site 1 of a Kerr dimer. Triangles mark the resonances $\nu=K/N$ of Eq.~\eqref{eq:rule}, and other peaks arise from Kerr-assisted partial transfers. Parameters are given in the End Matter.}
\label{fig1}
\end{figure}

Periodic driving of interacting particles offers such transport. In photon-assisted tunneling, a particle crosses an energy offset between neighboring sites by absorbing or emitting drive quanta, and the drive sets the amplitude and phase of the hop~\cite{Eckardt2017,Weitenberg2021,Rosen2024}. Strongly interacting particles on the same site form a bound cluster whose energy change on tunneling grows with the number of particles it contains, so the cluster can tunnel resonantly when the offset equals a fraction of the drive quantum, such as one half for pairs or one third for triplets. This fractional photon-assisted tunneling was predicted for driven Bose-Einstein condensates and few-atom double wells~\cite{Eckardt2005,Teichmann2009,Esmann2011}, and driven cotunneling of bound atom pairs has been observed in optical superlattices~\cite{Chen2011}. Periodic driving can also separate bound pairs from unpaired particles~\cite{Kudo2009,Hubner2022} and generate occupation-dependent tunneling amplitudes and Peierls phases~\cite{Meinert2016,Gorg2019,Klemmer2024,Kwan2024}. Superconducting circuits combine these ingredients with long-lived stored photonic states~\cite{Carusotto2020,Saxberg2022,Zhang2023,Karamlou2024}, as shown by photon bound states in transmon arrays~\cite{Morvan2022}, synthetic magnetic fields from parametric modulation~\cite{Rosen2024}, strongly correlated photonic phases~\cite{Wang2024}, and Floquet many-body dynamics on superconducting processors~\cite{Mi2022}. These elements have not yet been combined into an operation that sorts the Fock components of a stored state onto different sites.

Here we show theoretically that fractional photon-assisted tunneling provides such an operation. When two sites differ in frequency by half the drive frequency, a bound pair exchanges one full drive quantum and tunnels resonantly, whereas a single photon and an intact triplet are off resonance, provided strong onsite interaction separates these resonances from cluster-breaking processes. In a ring of three coupled Kerr resonators, we choose the offsets so that a single photon oscillates between two sites while a pair can reach the whole ring. A synthetic flux from the modulation phases and from interference between virtual tunneling paths steers the pair to the remaining site, and a triplet stays in place, so the one-, two-, and three-photon components occupy different sites at a common time. For Kerr-model parameters representative of superconducting circuits, the coherent sorting reaches target probabilities above 0.95 for all three components, whereas a passive linear network fed from one mode cannot exceed 0.131. Each Fock component then becomes accessible without an ancillary qubit, which enables approximate single-shot discrimination of zero to three photons with on/off detectors, photon-number-selective phase control, and entanglement between separate sites. The sorter thus acts for photon number as a polarizing beam splitter does for polarization, mapping an internal quantum number coherently onto position.

\emph{Model.---} We consider a ring of $M$ sites with periodically modulated onsite energies [Fig.~\figpanel{fig1}{a}], described by the driven Bose-Hubbard Hamiltonian ($\hbar=1$ hereafter)
\begin{align}
H(t)=&\sum_j\left[\epsilon_j+A_j\cos(\omega_dt+\varphi_j)\right]n_j+\frac{U}{2}\sum_j n_j(n_j-1)\nonumber\\
&-J\sum_{\langle i,j\rangle}\bigl(a_i^\dagger a_j+\mathrm{H.c.}\bigr),
\label{eq:H}
\end{align}
where $a_j$ ($a^\dag_j$) is the annihilation (creation) operator at site $j$, $n_j=a_j^\dagger a_j$ is the corresponding number operator, $\epsilon_j$ is the static frequency of site $j$, $U$ is the onsite interaction, and $J$ is the nearest-neighbor hopping amplitude, with each bond counted once. The site frequencies are modulated at a common frequency $\omega_d$, with site-dependent amplitudes $A_j$ and phases $\varphi_j$. Equation~\eqref{eq:H} describes coupled Kerr resonators as well as bosonic atoms in a modulated optical lattice~\cite{Meinert2016,Weitenberg2021}. We use the language of photons and resonators and express energies in units of $J$. In a transmon implementation, $U<0$ is the Kerr nonlinearity and the frequency modulation can be realized through flux control~\cite{zhou2021rapid,Rosen2024}, while any accompanying variations in $U$ and $J$ are neglected.

To identify the resonant tunneling processes, we transform to the interaction picture with respect to the diagonal part of Eq.~\eqref{eq:H}. A photon hopping from site $j$ to site $i$ then acquires the time-dependent phase factor $\exp[i\Delta E\,t+i\eta_{ij}\sin(\omega_dt+\theta_{ij})]$. Here $\Delta E=\Delta_{ij}+U(n_i-n_j+1)$ is the static energy change of this hop, with $\Delta_{ij}=\epsilon_i-\epsilon_j$ and $n_i$, $n_j$ denoting the occupations before the hop, and the effective modulation parameters are defined by $\eta_{ij}\exp(i\theta_{ij})=[A_i\exp(i\varphi_i)-A_j\exp(i\varphi_j)]/\omega_d$. This factor is a sum of harmonics $J_p(\eta_{ij})\exp[i(\Delta E+p\omega_d)t+ip\theta_{ij}]$ over integer $p$, where $J_p$ is the Bessel function of the first kind of order $p$.

Each harmonic corresponds to a tunneling process involving $p$ drive quanta, which becomes resonant when $\Delta E + p\omega_d = 0$. For a single photon, this gives the familiar effective hopping amplitude $t_{ij}=-J\,J_{p}(\eta_{ij})\,e^{ip\theta_{ij}}$ with $p=-\Delta_{ij}/\omega_d\in\mathbb Z$~\cite{Eckardt2005,Eckardt2017}.
For $|U|\gg J$, photons occupying the same site form a bound cluster, provided that the periodic drive does not break it apart resonantly~\cite{Morvan2022,Martinez2023}. Transferring an $N$-photon cluster between two sites preserves its interaction energy but changes its onsite energy by $N\Delta_{ij}$. The drive can compensate this energy difference only by exchanging an integer number of drive quanta. Defining $\nu_{ij}=-\Delta_{ij}/\omega_d$, we obtain the photon-number selection rule
\begin{equation}
N\nu_{ij}\in\mathbb{Z}.
\label{eq:rule}
\end{equation}
Equation~\eqref{eq:rule} expresses quasienergy conservation for a composite particle and identifies the bare resonances for the transfer of an intact cluster. Virtual hopping shifts their centers, and interference between hopping paths sets their strengths. The bare resonance condition therefore depends only on the total offset $N\Delta_{ij}$, just as the charge $2e$ of a Cooper pair sets the voltage spacing of Shapiro steps~\cite{Shapiro1963}. A half-integer offset $\nu_{ij}=1/2$ makes intact pairs resonant while leaving single photons and intact triplets off resonance, as illustrated in Fig.~\figpanel{fig1}{b}. More generally, an offset $\nu_{ij}=a/b$ in lowest terms satisfies the bare resonance condition for every intact cluster whose photon number is a multiple of $b$, and an integer offset satisfies it for all photon numbers. Figure~\figpanel{fig1}{c} shows these fractional resonances in the transferred mean occupation of a driven Kerr dimer, a bosonic Josephson junction~\cite{Barzanjeh2016}, where photon pairs show additional resonances at half-integer values of $\nu$ and triplets at multiples of one third. These resonances generally narrow with increasing $N$, reflecting the higher-order nature of cluster tunneling. Choosing the offsets of a network thus defines photon-number-dependent transport pathways.

\begin{figure}[t]
\includegraphics[width=\linewidth]{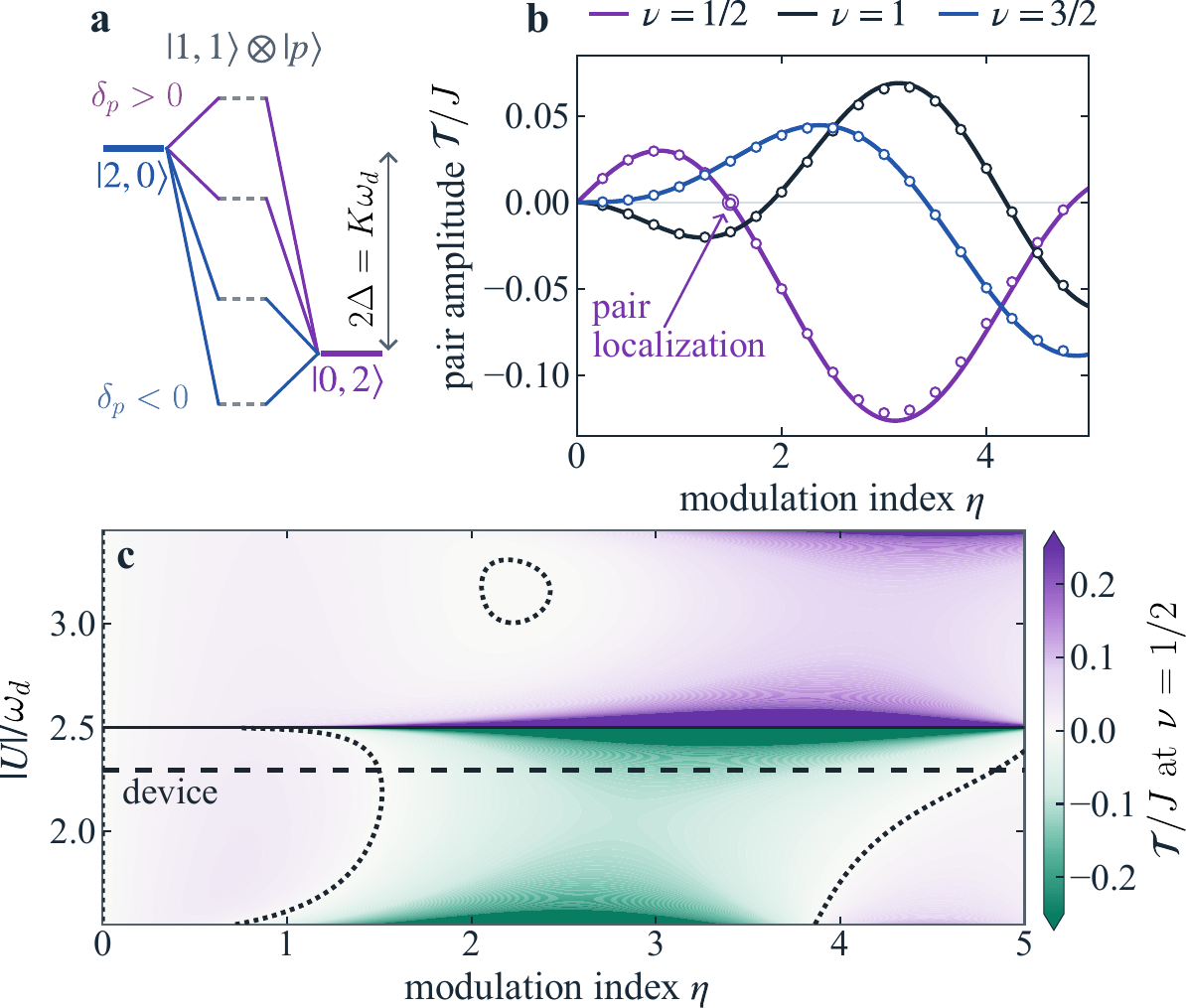}
\caption{Drive-controlled pair tunneling. (a) Virtual tunneling pathways through $|1,1\rangle$ dressed by $p$ drive quanta. Paths with positive and negative detunings $\delta_p$ can interfere destructively. (b) Signed pair-hopping amplitude $\mathcal T$ versus modulation index $\eta$ for $\nu=1/2$, $1$, and $3/2$, from the second-order theory of Eq.~\eqref{eq:T} (solid curves) and from exact Floquet calculations (circles). (c) Second-order $\mathcal T$ versus $\eta$ and $|U|/\omega_d$ at $\nu=1/2$. Dotted contours mark $\mathcal T=0$, the solid line marks a resonant virtual state, and the dashed line marks the operating value $|U|/\omega_d=36.7/16$. Zero contours are omitted where the second-order approximation is unreliable~\cite{SM}. The color scale saturates outside the displayed range. Parameters are given in the End Matter.}
\label{fig2}
\end{figure}

Beyond selecting the resonant channels, the periodic drive also controls their tunneling amplitudes and phases. For a bound pair, transfer between sites $j$ and $i$ proceeds through virtual intermediate states $|1_i1_j\rangle$ dressed by different numbers of drive quanta [Fig.~\figpanel{fig2}{a}]. The two successive tunneling processes exchange $p$ and $K-p$ drive quanta, respectively, where $K=2\nu_{ij}$ is an integer at resonance. Provided these intermediate states remain off-resonant, eliminating them to second order in $J$ gives
\begin{equation}
\begin{split}
\mathcal T_{ij}&=-2J^2e^{iK\theta_{ij}}S_{ij}, \\ S_{ij}&=\sum_{p}\frac{J_p(\eta_{ij})J_{K-p}(\eta_{ij})}{\Delta_{ij}-U+p\,\omega_d}.
\end{split}
\label{eq:T}
\end{equation}
Equation~\eqref{eq:T} reveals two complementary forms of control. The factor $e^{iK\theta_{ij}}$ determines the modulation-induced contribution to the tunneling phase, while the real-valued sum $S_{ij}$ describes the interference between virtual Floquet pathways. For a static dimer without offset, where $K=\eta_{ij}=\Delta_{ij}=0$, only the $p=0$ term survives and Eq.~\eqref{eq:T} reduces to the superexchange amplitude $2J^2/U$, whose sign is fixed by the interaction. Floquet dressing creates virtual pathways with both positive and negative detunings, weighted by $J_pJ_{K-p}$, which depend on the modulation index $\eta_{ij}$. Destructive interference can suppress pair tunneling even when the resonance condition in Eq.~\eqref{eq:rule} is satisfied. This pair analog of coherent destruction of tunneling~\cite{Grossmann1991,Kudo2009} arises from the cancellation of virtual processes and not from a zero of a single-photon hopping amplitude. When $S_{ij}$ changes sign across such a cancellation point, the phase of $\mathcal T_{ij}$ shifts by $\pi$. The modulation phases and these interference-induced sign changes jointly set the synthetic flux experienced by bound pairs in the ring. 

For a driven dimer (with bond subscripts omitted), we test Eq.~\eqref{eq:T} against the exact Floquet effective Hamiltonian of the bound-pair manifold, obtained by des Cloizeaux block diagonalization~\cite{desCloizeaux1960,SM}. The second-order expression closely reproduces both the magnitude and sign of the effective hopping amplitude [Fig.~\figpanel{fig2}{b}]. For the half-integer resonance $\nu=1/2$, the pair hopping can reach $|\mathcal T|\simeq0.12J$, and destructive interference suppresses it near $\eta\simeq1.5$. 
Figure~\figpanel{fig2}{c} maps the pair-hopping amplitude as a function of $\eta$ and $|U|/\omega_d$. The zero contours separate regions of opposite sign, and the singular line at $|U|/\omega_d=5/2$ marks a resonant virtual state where the second-order approximation fails.

These tunable hopping phases give rise to a synthetic magnetic flux for bound photons moving around a closed loop. In a static lattice, a bound photon pair already escapes an Aharonov-Bohm cage that confines single photons~\cite{Martinez2023}, and the periodic drive makes this photon-number dependence tunable. When resonant tunneling is allowed for an $N$-photon cluster along every bond, the effective flux is, to leading order,
\begin{equation}
\Phi_N\simeq N\sum_{j\to i}\nu_{ij}\theta_{ij}+\pi N_-^{(N)},
\label{eq:flux}
\end{equation}
where the sum runs over the oriented bonds $j\to i$ of the loop. We define $\Phi_N$ as the phase of the product of $-H^{(N)}_{ij}$ over the bonds of the loop $1\to2\to3\to1$, where $H^{(N)}_{ij}$ is the effective hopping amplitude of the cluster, equal to $t_{ij}$ for $N=1$ and $\mathcal T_{ij}$ for $N=2$. Writing $-H^{(N)}_{ij}=r_{ij}\mathrm{exp}(iN\nu_{ij}\theta_{ij})$ with real $r_{ij}$, $N_-^{(N)}$ counts the bonds with $r_{ij}<0$. The two terms reflect the modulation phases and interference-induced sign changes of the hopping amplitudes, so the flux of a composite excitation is not simply proportional to its particle number. In a loop of integer-resonance bonds, $\Phi_2\simeq2\Phi_1+\pi N_-^{(2)}$ (mod $2\pi$), and these sign changes can give single photons and pairs fluxes of opposite sign and opposite preferred directions of transport~\cite{SM}. The flux is gauge invariant and depends on the modulation phases only through their differences, since the resonance orders sum to zero around a closed loop. A flux different from $0$ and $\pi$ (mod $2\pi$) breaks time-reversal symmetry of the effective Hamiltonian for the corresponding photon number. For photon-number sorting, we exploit half-integer bonds, which enable resonant pair hopping while suppressing single-photon hopping. Since the static frequency offsets sum to zero around a closed loop, the number of half-integer bonds must be even when all other bonds have integer offsets. A triangular ring can therefore have two half-integer bonds and one integer bond, allowing single photons and bound pairs to experience different effective transport networks.
\begin{figure}[t]
\includegraphics[width=\linewidth]{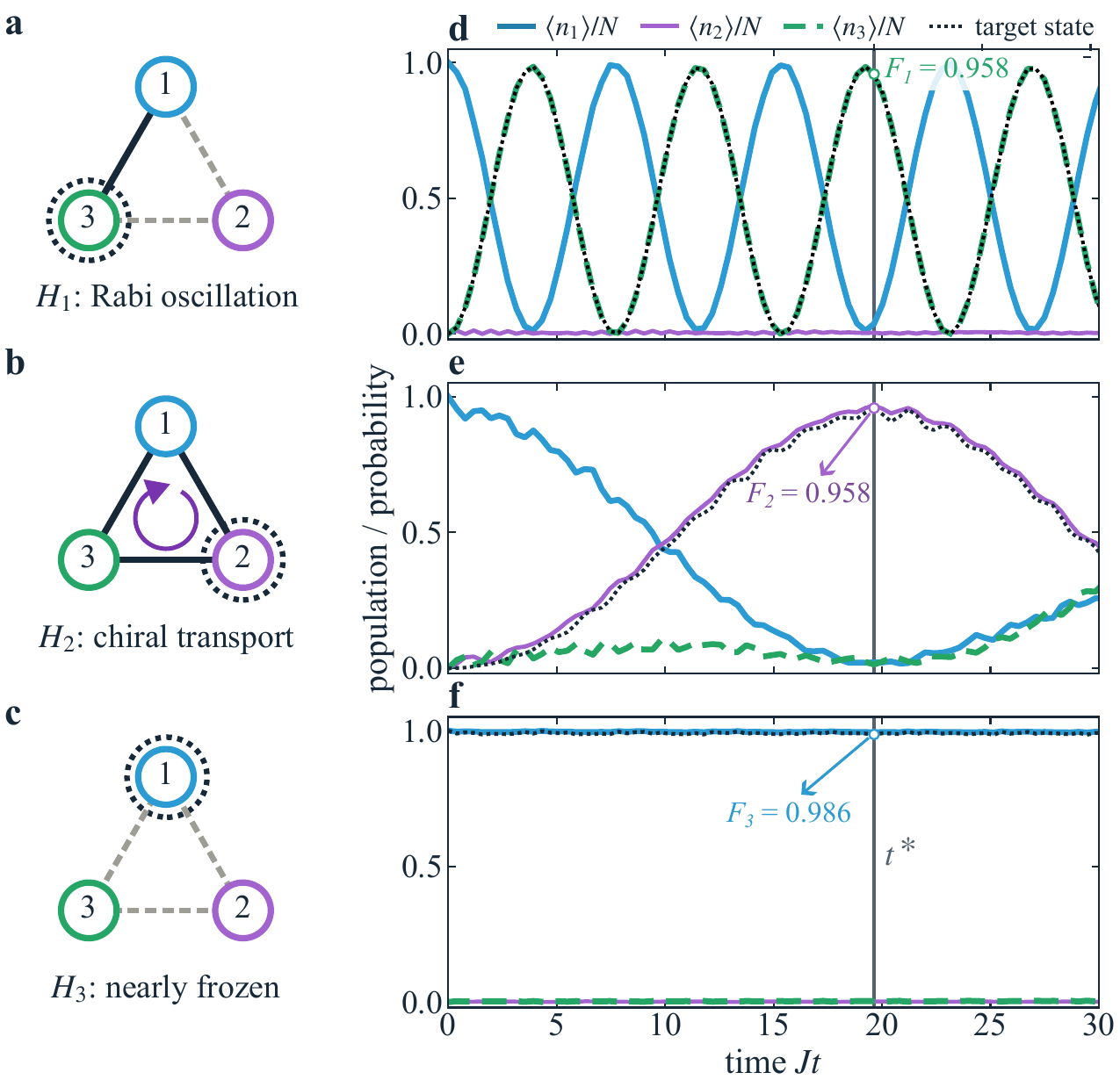}
\caption{Photon-number sorting in a three-site Kerr ring. (a)--(c) Effective transport networks for a single photon, a bound pair, and a triplet. Solid (dashed) bonds indicate resonant (suppressed) tunneling, and dashed circles mark the target sites. (d)--(f) Stroboscopic dynamics from the full time-dependent Hamiltonian, for the initial state $|N,0,0\rangle$ with $N=1,2,3$, respectively. Colored solid and dashed curves show the normalized site occupations $\langle n_j\rangle/N$, and black dotted curves show the target-state probabilities $F_N$. Open circles and vertical gray lines mark the sorting time $t^*=50T_d$, where $T_d=2\pi/\omega_d$. Parameters are given in the End Matter.}
\label{fig3}
\end{figure}

We now apply this principle to a three-site ring with $\omega_d=16J$ and $U=-36.7J$. For $J/2\pi=6$~MHz, these values correspond to the transmon-scale parameters $U/2\pi\simeq-220$~MHz and $\omega_d/2\pi=96$~MHz. The nominal static frequencies $\epsilon_j^{(0)}=-(j-1)\omega_d/2$ give half-integer resonance orders ($\nu=1/2$) for the hops $1\to2$ and $2\to3$, and an integer order ($\nu=-1$) for $3\to1$. Site 1 is unmodulated, and the remaining parameters are listed in the End Matter. Since the Hamiltonian conserves the total photon number, each Fock component evolves within its own photon-number sector. The resulting photon-number-dependent transport pathways are illustrated in Figs.~\figpanel{fig3}{a}--\figpanel{fig3}{c}.

For a single photon, only bond 1--3 supports leading-order resonant tunneling, with the effective amplitude $t_{13}$. The photon therefore undergoes Rabi oscillations between sites 1 and 3, while site 2 remains nearly unoccupied [Fig.~\figpanel{fig3}{d}]. A bound pair, by contrast, can tunnel along all three bonds and experiences a synthetic flux $\Phi_2=0.52\pi$. A flux close to $\pi/2$ with comparable hopping amplitudes favors directional transfer around a three-site ring~\cite{Roushan2017,Du2021transfer,Du2023DFI}, and here it sends the pair from site 1 to site 2 while suppressing transfer to site 3 [Fig.~\figpanel{fig3}{e}], a form of nonreciprocal state transfer~\cite{Barzanjeh2026}. At the sorting time, the pair transfer probability is 0.958 from site 1 to site 2 and 0.157 in the reverse direction, while a single photon undergoes reciprocal exchange between sites 1 and 3. Setting the flux to zero at fixed hopping magnitudes instead leaves substantial pair populations at both sites 2 and 3. For a triplet, the half-integer bonds are off-resonant, and the tunneling along bond 1--3 is a weak third-order process, so the three-photon component remains mainly at site 1 [Fig.~\figpanel{fig3}{f}].

To achieve simultaneous sorting, the single-photon Rabi oscillation must be synchronized with the pair transfer. Specifically, the single photon should complete an odd number of half-periods when the pair reaches site 2, giving $t^\ast\simeq(2m+1)\pi/(2|t_{13}|)$. For $m=2$, this condition closely predicts the numerically optimized sorting time $t^\ast=50T_d\simeq19.6/J$, where $T_d=2\pi/\omega_d$, or $0.521~\mu$s in the circuit example. At the sorting time, the full time-dependent simulations give the target-state probabilities $F_n$ (defined in the End Matter), with $F_1=0.958$, $F_2=0.958$, and $F_3=0.986$ for reaching $|0,0,1\rangle$, $|0,2,0\rangle$, and $|3,0,0\rangle$ from one, two, and three photons at site 1, respectively [Figs.~\figpanel{fig3}{d}--\figpanel{fig3}{f}]. These values cannot be reached by passive linear evolution of the same input, since a number-conserving linear network fed from one occupied input mode, with vacuum in all other modes and without measurement or feedforward, obeys $\min(F_1,F_2)\le(3-\sqrt5)/2\simeq0.382$, and $\min(F_1,F_2,F_3)\le0.131$ for all three sectors (End Matter).

Without dissipation, the evolution is unitary, and the sorting fidelity is limited only by leakage from the target configurations. The input is a superposition of the lowest levels of site 1, prepared by local multilevel control. For an input state containing up to three photons, after correcting deterministic phases by local phase rotations, the ideal mapping takes $\sum_nc_n|n,0,0\rangle$ to $|\psi_{\rm id}\rangle=c_0|0,0,0\rangle+c_1|0,0,1\rangle+c_2|0,2,0\rangle+c_3|3,0,0\rangle$.
For arbitrary input superpositions, we use the Haar-averaged isometry fidelity $\overline F$ over the four-dimensional input subspace~\cite{Pedersen2007}, defined in the End Matter. Unlike the target-state probabilities \(F_n\), \(\overline F\) is also sensitive to the coherence between Fock components.

\begin{figure}[t]
\includegraphics[width=\linewidth]{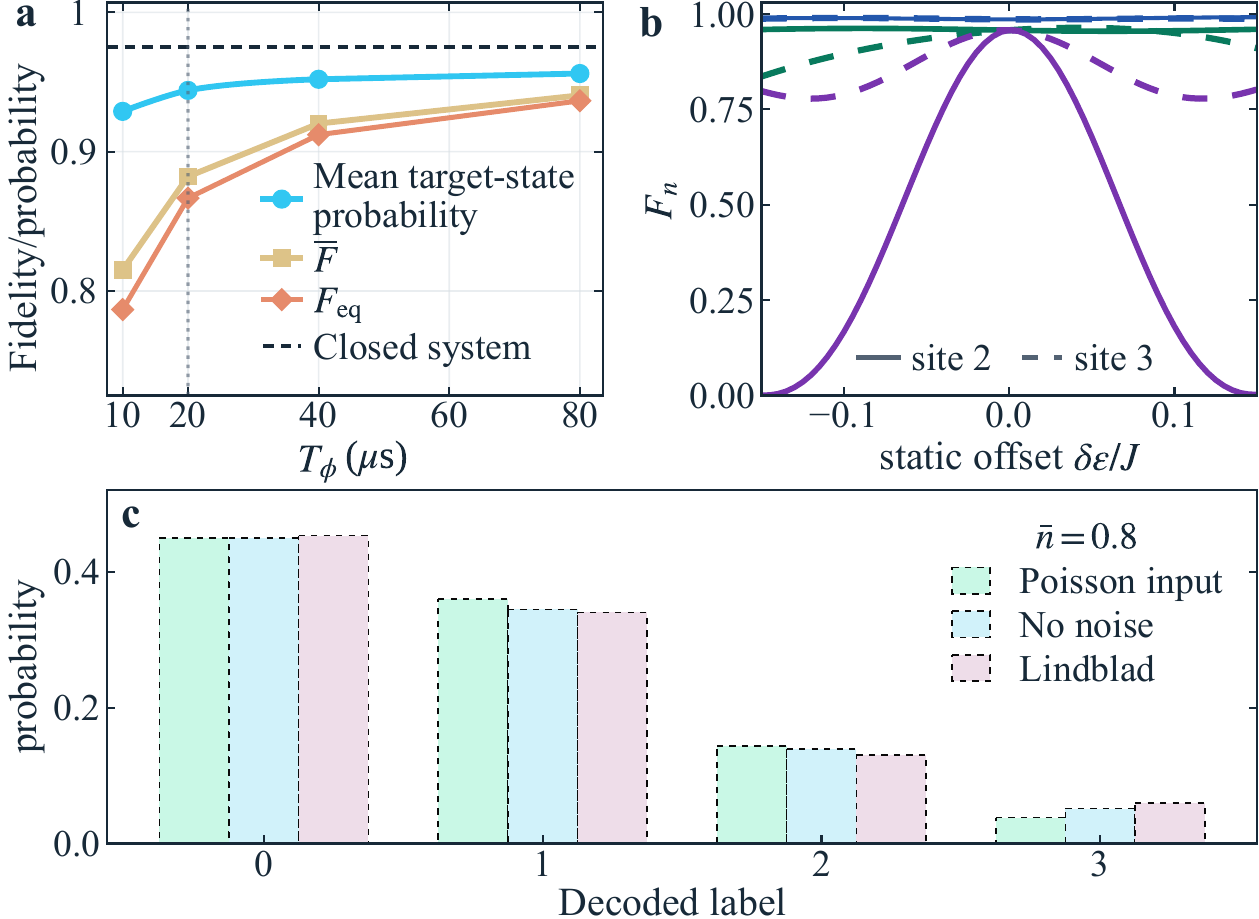}
\caption{Coherence, robustness, and binary photon-number readout. (a) Mean target-state probability, Haar-averaged fidelity $\overline F$, and equal-superposition fidelity $F_{\rm eq}$ versus pure-dephasing time $T_\phi$ at $T_1=50~\mu$s. The horizontal dashed line is the closed-system $\overline F$. (b) Closed-system $F_1$ (blue), $F_2$ (purple), and $F_3$ (green) versus a static frequency offset $\delta\epsilon$ on site 2 (solid) or site 3 (dashed). (c) Poisson input distribution with $\bar n=0.8$ and photon-number labels decoded from ideal on/off detectors after unitary and after dissipative sorting, the latter with $T_1=50~\mu$s and $T_\phi=20~\mu$s. The $n\ge4$ input tail (0.91\%) is omitted without renormalization. All panels use $t^*=50T_d$ and the parameters of Fig.~\ref{fig3}.}
\label{fig4}
\end{figure}

Figure~\figpanel{fig4}{a} compares \(\overline F\) with the mean target-state probability \(\frac14\sum_{n=0}^{3}F_n\), which includes the vacuum, and with the fidelity \(F_{\mathrm{eq}}\) of the equal superposition of the four Fock states. In the closed system, both \(\overline F\) and \(F_{\mathrm{eq}}\) reach 0.975, and every input superposition is sorted with fidelity of at least $\min_nF_n\simeq0.958$ (End Matter). For $JT_1\simeq1900$ and $JT_\phi\simeq750$, which correspond to $T_1=50~\mu$s and $T_\phi=20~\mu$s in the circuit example, \(\overline F\) and \(F_{\mathrm{eq}}\) decrease to 0.882 and 0.867, respectively, compared with a mean target-state probability of 0.944. Both fidelities are more sensitive to dephasing than the mean target-state probability. The coherence between the vacuum and a cluster of $n$ photons decays at the rate $n^2/T_\phi$, nine times faster for a triplet than for a single photon~\cite{SM}.

Static frequency errors detune the pair resonances. In Fig.~\figpanel{fig4}{b}, we vary the frequency of site 2 or 3 with all other parameters fixed. The pair target-state probability $F_2$ remains above $0.9$ for offsets of approximately $\pm 0.02 J$ on site 2 and $\pm 0.04 J$ on site 3, corresponding to about $\pm120$ and $\pm240$~kHz for $J/2\pi=6$~MHz. The pair resonance therefore sets the frequency-calibration requirement of the protocol. At this operating point, triplet retention also exceeds 0.95 for $|3\rangle$-level energy corrections between about $-4.5J$ and $+0.9J$, so a transmon design must include the measured spectrum (End Matter). A faster variant, in which a detuning instead of the flux guides the pair, reaches $\overline F=0.926$ under the same dissipation with a wider frequency tolerance. Therefore, the flux sets the direction of pair transfer but is not required for sorting (End Matter). 

Spatial separation also enables approximate single-shot discrimination of zero to three photons with binary detectors. In Fig.~\figpanel{fig4}{c}, a coherent state with mean photon number $\bar n=0.8$ is sorted and detected by ideal on/off detectors at the three sites. A single click at site 3, 2, or 1 is assigned the photon-number label 1, 2, or 3, respectively, while no click is assigned the label 0 and multiple clicks are inconclusive. The decoded distribution approximately reproduces the Poisson input, with deviations from imperfect sorting and photon loss~\cite{SM}. With the dissipation considered above, one-, two-, and three-photon inputs receive the correct label with probabilities of 0.937, 0.894, and 0.969, and a single photon receives the triplet label with probability 0.048 (End Matter). In superconducting circuits, tunable couplers could release the stored photons into separate waveguides for binary detection~\cite{Lescanne2020,Besse2020,Balembois2025}.

In larger networks, bonds with other fractional offsets, such as $\nu=1/3$ for triplets, open further photon-number-selective channels, at rates that decrease with the photon number (End Matter). In the Kerr model, four- and five-photon inputs also remain at site 1 with probability above 0.998 and receive the same label as a triplet. The mechanism requires a modulated onsite energy and an interaction strong enough to separate intact-cluster resonances from cluster-breaking processes. In optical lattices, the interaction and the modulation can be tuned over wide ranges~\cite{Meinert2016,Weitenberg2021}, and sorting would convert the occupation of a site into position before fluorescence imaging, which usually resolves only its parity~\cite{Gross2021}. In coupled photonic or polaritonic cavities, reaching $|U|\gg J$ remains the main requirement.

\emph{Conclusions.---} We have shown that fractional Floquet resonances give different particle-number sectors of an interacting bosonic lattice different effective transport networks, and that interference between virtual tunneling pathways controls the synthetic flux of composite excitations. In a ring of three Kerr resonators, these mechanisms sort the one-, two-, and three-photon components of a stored state onto different sites in a single coherent operation, well beyond the limit of passive linear transport. Converting photon number into position is useful in three ways. On/off detectors at the three sites distinguish zero to three photons in a single shot with high probability, building on established techniques for the capture, release, and detection of microwave photons~\cite{Lescanne2020,Besse2020,Reuer2022}. A frequency shift at each site imprints an independent phase on each component, and inverting the modulation phases reverses the transport at stroboscopic times with average return probabilities of about 0.92, 0.92, and 0.97~\cite{SM}. This sequence is an approximate photon-number-selective phase gate without an ancilla, complementing SNAP gates~\cite{Heeres2015,Kudra2022,Eickbusch2022}. An input $(|1\rangle+|2\rangle)/\sqrt2$ maps ideally to $(|0,0,1\rangle+|0,2,0\rangle)/\sqrt2$, which entangles sites 2 and 3 and can be released into separate waveguides as path-entangled microwave radiation~\cite{Mohamed2024}. These functions are relevant to qudit and bosonic-code processors~\cite{Brock2025} and to photonic quantum simulators in which bound pairs must be distinguished from single excitations~\cite{Morvan2022}. Loading itinerant multiphoton fields into the nonlinear input site remains an open design problem. Particle-number-dependent Floquet transport thus provides a general approach to the measurement and coherent control of interacting bosonic states.

\begin{acknowledgments}
\emph{Acknowledgments.---} B.A. acknowledges support from the IRA Programme (project No. FENG.02.01-IP.05-0006/23), financed by the FENG programme 2021--2027, Priority FENG.02, Measure FENG.02.01, with support from the Foundation for Polish Science. L.D. acknowledges financial support by the Knut och Alice Wallenberg Stiftelse through project grant No. 2022.0090. S.B. acknowledges support from the Natural Sciences and Engineering Research Council of Canada (NSERC) through a Discovery Grant and from the University of Calgary.
\end{acknowledgments}

\emph{Data availability.---} The data that support the findings of this article are not publicly available. The data are available from the authors upon reasonable request.

\vspace{1em}
\begin{center}\textbf{End Matter}\end{center}

\emph{Appendix A: Operating point.---} The ratio $|U|/\omega_d\simeq2.29$ lies away from integer and half-integer values, where the drive would break a bound pair resonantly, and the smallest pair-breaking detunings are $3.3J$ on the half-integer bonds and $4.7J$ on the integer bond~\cite{SM}. The static frequencies include small Stark-shift corrections and read $(\epsilon_1,\epsilon_2,\epsilon_3)/J=(0.009,-8.000,-16.009)$. The modulation parameters are $(A_2,A_3)/\omega_d=(2.247,2.806)$ and $(\varphi_2,\varphi_3)/\pi=(-0.685,-0.054)$~\cite{SM}. For $J/2\pi=6$~MHz, the amplitudes $A_2/2\pi\simeq216$~MHz and $A_3/2\pi\simeq269$~MHz are comparable to $|U|$, so a quantitative device design requires a circuit-level model beyond Eq.~\eqref{eq:H}~\cite{didier2018analytical}. In a uniform three-site ring, a flux $\Phi_2=\pi/2$ produces equally spaced eigenenergies and perfect directional transfer between neighboring sites in a time $2\pi/(3\sqrt3\,|\mathcal T|)$~\cite{Roushan2017,Du2021transfer}. The residual errors at the sorting time arise mainly from weak pair splitting, with the two photons occupying different sites, from unequal pair-hopping amplitudes, and from weak off-resonant single-photon tunneling. The dimer calculations of Figs.~\figpanel{fig1}{c} and~\ref{fig2} use $\omega_d=16J$, $(\epsilon_1,\epsilon_2)=(\nu\omega_d,0)$ with $\nu\ge0$, $A_2=0$, and $\varphi_1=0$. Figure~\figpanel{fig1}{c} uses $U=-36.7J$ and $A_1=1.8\omega_d$. Figure~\ref{fig2} uses $A_1=\eta\omega_d$, with $U=-36.7J$ in panel (b) and $U<0$ varied in panel (c), and shows the amplitude $\mathcal T_{21}$ in this phase convention. Figures~\ref{fig3} and~\ref{fig4} use the ring parameters above with $A_1=0$.

\emph{Appendix B: Fidelity measures and linear bound.---} The target-state probability is \(F_n(t)=\langle\tau_n|\rho_n(t)|\tau_n\rangle\), where \(\rho_n(t)\) is the evolved state for an initial Fock state \(|n\rangle\equiv|n,0,0\rangle\) and \(|\tau_n\rangle\) is the corresponding target state~\cite{SM}. In our model, $F_0=1$ for the vacuum. The Haar-averaged isometry fidelity is
\begin{equation}
\overline F=\int d\psi\,
\langle\psi_{\mathrm{id}}|
\mathcal E(|\psi\rangle\langle\psi|)
|\psi_{\mathrm{id}}\rangle,
\label{eq:Haar}
\end{equation}
where $\mathcal E$ denotes the phase-corrected quantum channel obtained from the full time-dependent Lindblad dynamics, $|\psi_{\rm id}\rangle$ is the ideal output defined in the main text, and $d\psi$ denotes the normalized Haar measure over all pure states $|\psi\rangle$ in the input subspace spanned by $\{|0\rangle, |1\rangle, |2\rangle, |3\rangle\}$. The equal-superposition fidelity is \(F_{\mathrm{eq}}=\langle\psi_{\mathrm{eq,id}}|\mathcal E(|\psi_{\mathrm{eq}}\rangle\langle\psi_{\mathrm{eq}}|)|\psi_{\mathrm{eq,id}}\rangle\), with \(|\psi_{\mathrm{eq}}\rangle=\frac12\sum_{n=0}^{3}|n\rangle\) and $|\psi_{\mathrm{eq,id}}\rangle$ its ideal output. For the linear bound, consider any passive, number-conserving linear network with one occupied input mode, vacuum in all other input modes, and no measurement or feedforward. A single photon reaches site $j$ with probability $p_j$, and two photons from the same mode both reach it with probability $p_j^2$. The assignments of the main text require $F_1=p_3$ and $F_2=p_2^2$ with $p_2+p_3\le1$, so that $\min(F_1,F_2)\le\max_x\min(1-x,x^2)=(3-\sqrt5)/2\simeq0.382$. Including the triplet, which stays at site 1 with probability $F_3=p_1^3$, and using $p_1+p_2+p_3\le1$, the smallest probability $f=\min(F_1,F_2,F_3)$ obeys $f+f^{1/2}+f^{1/3}\le1$, so that $f\le0.131$. For the closed-system sorter, photon-number conservation removes all cross terms between sectors, and the phase-corrected fidelity of an input $\sum_nc_n|n\rangle$ is $(\sum_n|c_n|^2F_n^{1/2})^2\ge\min_nF_n$.

\emph{Appendix C: Robustness and alternative operating points.---} The sensitivity to static frequency errors reflects the weak effective pair hopping. A frequency offset \(\delta\epsilon\) shifts the energy of a localized pair by \(2\delta\epsilon\), which becomes comparable to the pair-hopping amplitudes of about $0.05J$~\cite{SM} and detunes the transfer. This reflects a general trade-off. A larger virtual detuning $\delta$ suppresses pair breaking as $(J/\delta)^2$ but slows pair hopping as $J^2/\delta$, which narrows the resonance and lengthens the protocol. The same reasoning applies to larger clusters. To leading order in perturbation theory, and for nonresonant intermediate states, the hopping amplitude of an $N$-photon cluster scales as $J^N/\delta^{N-1}$, so sorting larger photon numbers requires stronger hopping or smaller detunings. The triplet retention also depends on the energy of the $|3\rangle$ level, which in a transmon deviates from the Kerr spectrum. At the
operating point of Fig.~\ref{fig3}, adding a shift $\delta_3$ to every site occupied by three photons leaves $F_1$ and $F_2$ unchanged and keeps $F_3>0.95$ for $-4.5J\le\delta_3\le0.94J$ and $F_3>0.98$ for $-3.2J\le\delta_3\le0.6J$. Near $\delta_3\simeq1.5J$, an intermediate state in which one photon leaves the triplet across a half-integer bond, detuned by only about $1.4J$ for $\delta_3=0$, becomes resonant and $F_3$ drops below 0.1.

The operating point of Fig.~\ref{fig3} is not unique. A variant that detunes site 3 for pairs sorts in 30 drive periods with $\overline F=0.984$, or $0.926$ with the same dissipation, and tolerates site-2 offsets of $\pm0.035J$~\cite{SM}. Its pair transfer is approximately reciprocal, with probabilities of 0.963 and 0.917 in the two directions, which shows that the synthetic flux provides directionality and is not required for sorting itself.

\emph{Appendix D: Readout assignment matrix.---} Table~\ref{tab:readout} lists the probability $P(k|n)$ that ideal on/off detectors assign the label $k$ to an input with $n$ photons, for the operating point of Fig.~\ref{fig3} with $T_1=50~\mu$s and $T_\phi=20~\mu$s. In the closed system, the diagonal entries equal the target-state probabilities $F_n$. With photon loss, they exceed $F_n$ for $n\geq2$, since a surviving photon at the intended site still gives the correct input label.

\begin{table}[t]
\caption{Assignment probabilities $P(k|n)$ for ideal on/off detectors with $T_1=50~\mu$s and $T_\phi=20~\mu$s. Outcomes with clicks at several sites are inconclusive (inc).}
\label{tab:readout}
\begin{ruledtabular}
\begin{tabular}{cccccc}
$n$ & $k=0$ & $k=1$ & $k=2$ & $k=3$ & inc\\
\hline
0 & 1.000 & 0.000 & 0.000 & 0.000 & 0.000\\
1 & 0.010 & 0.937 & 0.005 & 0.048 & 0.000\\
2 & 0.000 & 0.025 & 0.894 & 0.038 & 0.043\\
3 & 0.000 & 0.002 & 0.013 & 0.969 & 0.017\\
\end{tabular}
\end{ruledtabular}
\end{table}

\clearpage
\onecolumngrid  %

\setcounter{section}{0}
\setcounter{subsection}{0}
\setcounter{equation}{0}
\setcounter{figure}{0}
\setcounter{table}{0}

\renewcommand{\thesection}{\arabic{section}}
\renewcommand{\thesubsection}{\Alph{subsection}}
\renewcommand{\theequation}{S\arabic{equation}}
\renewcommand{\thefigure}{S\arabic{figure}}
\renewcommand{\thetable}{S\arabic{table}}
\renewcommand{\theHequation}{SM.\arabic{equation}}
\renewcommand{\theHfigure}{SM.\arabic{figure}}
\renewcommand{\theHtable}{SM.\arabic{table}}
\renewcommand{\theHsection}{SM.\arabic{section}}

\makeatletter
\renewcommand{\p@subsection}{\thesection}
\makeatother

\newcommand{\suppnote}[1]{%
    \refstepcounter{section}%
    \setcounter{subsection}{0}%
    \section*{Supplementary Note \arabic{section}. #1}%
    \addcontentsline{toc}{section}{Supplementary Note \arabic{section}. #1}%
}

\newcommand{\suppsubsection}[1]{%
    \refstepcounter{subsection}%
    \subsection*{\Alph{subsection}. #1}%
    \addcontentsline{toc}{subsection}{\Alph{subsection}. #1}%
}

\begin{center}
{\large\bfseries
Supplemental Material for
``Coherent Floquet Sorting of Fock States''
\par}

\vspace{0.8em}

{\normalsize Borhan Ahmadi,$^{1}$ Lei Du,$^{2}$ and Shabir Barzanjeh$^{3}$\par}

\vspace{0.4em}

{\small
$^{1}$International Centre for Theory of Quantum Technologies, University of Gda\'nsk, 80-309 Gda\'nsk, Poland\\
$^{2}$Department of Microtechnology and Nanoscience (MC2), Chalmers University of Technology, 412 96 Gothenburg, Sweden\\
$^{3}$Department of Physics and Astronomy, University of Calgary, Calgary, Alberta T2N 1N4, Canada
\par}
\end{center}

\vspace{1em}

This Supplemental Material provides additional theoretical derivations and numerical details supporting the results presented in the main text. We derive the Floquet-assisted tunneling amplitudes, photon-number selection rules, and synthetic-flux relations, and discuss the localization of bound photon clusters. We then describe the numerical methods, coherent-channel characterization, and binary photon-number readout model. Finally, we demonstrate photon-number-dependent chirality at integer resonances, provide the operating parameters of the proposed sorter, and discuss the assumptions and limitations of the effective Kerr model.

\suppnote{Floquet theory and photon-number-dependent tunneling}

\suppsubsection{Rotating frame and single-photon hopping}\label{singlephoton}

We first provide the rotating-frame derivation of the single-photon hopping amplitude introduced in the main text.
We decompose the Hamiltonian as $H(t)=H_0(t)+H_J$, where
\begin{eqnarray}
H_0(t)&=&\sum_j \left[\epsilon_j+A_j\cos(\omega_dt+\varphi_j)\right]n_j+\tfrac{U}{2}\sum_jn_j(n_j-1), \label{eq:SM_H0}\\ 
H_J&=&-J\sum_{\langle i,j\rangle}\left(a_i^\dagger a_j+\mathrm{H.c.}\right). 
\label{eq:SM_HJ}
\end{eqnarray}
Transforming the hopping term to the interaction picture defined by $R(t)=\exp[i\int_0^t H_0(s)\,ds]$, we obtain
\begin{equation}
R\,a_i^\dagger a_j\,R^\dagger=a_i^\dagger a_j\,\exp\bigl\{i\Delta E\,t+i[F_i(t)-F_j(t)]\bigr\},\qquad F_j(t)=\frac{A_j}{\omega_d}\sin(\omega_dt+\varphi_j).
\end{equation}
A time-independent phase $F_j(0)-F_i(0)$ has been absorbed into the site operators, which affects neither the populations nor the loop fluxes. Here, $\Delta E=\Delta_{ij}+U(n_i-n_j+1)$ is the change in static energy associated with a photon hopping from site $j$ to site $i$, with the occupation numbers evaluated before the hop. The difference between the modulation phases can be written as $F_i-F_j=\eta_{ij}\sin(\omega_dt+\theta_{ij})$, where
\begin{equation}
\eta_{ij}e^{i\theta_{ij}}=\frac{A_ie^{i\varphi_i}-A_je^{i\varphi_j}}{\omega_d}. 
\label{eq:SM_eta}
\end{equation}
Applying the Jacobi-Anger expansion $e^{i\eta\sin y}=\sum_{p=-\infty}^{\infty}J_p(\eta)e^{ipy}$ recovers the harmonic expansion used in the main text. For a single photon hopping to an empty site, $\Delta E=\Delta_{ij}$, and the harmonic satisfying $\Delta_{ij}+p\,\omega_d=0$ gives the resonant hopping amplitude $t_{ij}$ of the main text. The remaining off-resonant harmonics produce second-order energy shifts, given by 
\begin{equation}
\delta E^{(1)}_j=-J^2\sum_{i\in \mathrm{n.n.}(j)}\sum_{p}'\frac{J_p^2(\eta_{ij})}{\Delta_{ij}+p\,\omega_d}, 
\label{eq:SM_second_order}
\end{equation}
where the first sum runs over the nearest neighbors of site $j$, and the prime on the second sum excludes resonant terms satisfying $\Delta_{ij}+p\omega_d=0$. These Floquet-induced Stark shifts modify the effective resonance conditions and motivate the small static frequency corrections used in the sorting protocol.

\suppsubsection{Bound-pair tunneling}\label{boundpair}

To derive the effective pair-hopping amplitude, we consider the transfer of a bound pair from site $j$ to a neighboring site $i$, 
\begin{equation}
|0_i,2_j\rangle
\longrightarrow |1_i,1_j\rangle
\longrightarrow |2_i,0_j\rangle.
\label{eq:SM_pair_transfer}
\end{equation}
The first hop changes the static energy by $\Delta E_1=\Delta_{ij}-U$, while the second changes it by $\Delta E_2=\Delta_{ij}+U$. In the extended Floquet space, the intermediate state $|1_i1_j\rangle$, dressed by $p$ drive quanta, has an energy detuning $\delta_p=\Delta_{ij}-U+p\,\omega_d$ relative to the initial state. 

The pair transfer is resonant when $2\Delta_{ij}+K\omega_d=0$, where $K=2\nu_{ij}\in \mathbb{Z}$. The two successive hops then exchange $p$ and $K-p$ drive quanta, respectively. Eliminating the off-resonant intermediate states to second order in $J$~\cite{Eckardt2017}, we obtain
\begin{equation}
\mathcal{T}_{ij}=\sum_p\frac{(-\sqrt2J)J_{K-p}(\eta_{ij})e^{i(K-p)\theta_{ij}}\,(-\sqrt2J)J_p(\eta_{ij})e^{ip\theta_{ij}}}{-(\Delta_{ij}-U+p\,\omega_d)}=-2J^2e^{iK\theta_{ij}}S_{ij},
\end{equation}
which recovers Eq.~(3) of the main text. The common phase factor arises from the total exchange of $K$ drive quanta, while the sum $S_{ij}$ accounts for the interference between different virtual Floquet pathways.

The same second-order treatment also yields an energy shift of a pair localized at site $j$,
\begin{equation}
\delta E^{(2)}_j=-2J^2\sum_{i\in \mathrm{n.n.}(j)}\sum_p\frac{J_p^2(\eta_{ij})}{\Delta_{ij}-U+p\,\omega_d}.
\end{equation}
These shifts are generally site-dependent because the detunings and modulation amplitudes differ between bonds. These site-dependent shifts can detune the pair resonances by amounts comparable to the effective pair-hopping amplitudes $|\mathcal{T}_{ij}|$. To compensate for these shifts, we adjust the static frequencies according to 
\begin{equation}
\epsilon_j\longrightarrow \epsilon_j-\tfrac12[\delta E^{(2)}_j-\delta E^{(2)}_1], 
\end{equation}
taking site 1 as the reference. The factor $1/2$ accounts for the two photons occupying the same site. We further refine these corrections iteratively by using the diagonal elements of the exact Floquet effective Hamiltonian described in Supplementary Note~\ref{ExactFloquet}. 

The perturbative elimination is valid when the coupling to each relevant intermediate Floquet state is much smaller than its detuning, 
\begin{equation} \sqrt2J|J_p(\eta_{ij})|\ll|\Delta_{ij}-U+p\,\omega_d|. 
\label{eq:SM_elimination}
\end{equation}
For $\omega_d=16J$ and $U=-36.7J$, the minimum intermediate-state detunings are $3.3J$ and $4.7J$ for the half-integer and integer bonds, respectively. The corresponding admixture of states with photons on different sites is approximately 5--8\% on average. These results support the perturbative description of bound-pair tunneling, with residual pair splitting contributing to the deviations observed in the full time-dependent dynamics. In Fig.~2(c) of the main text, the zero contours of the second-order amplitude are omitted where the mixing parameter $\chi=\mathrm{max}_{p} \sqrt{2}J|J_p(\eta)|/|\Delta_{21}-U+p\omega_d|$ exceeds 0.25 (with $\Delta_{21}=-\omega_d/2$), since Eq.~\eqref{eq:SM_elimination} is no longer satisfied.

\suppsubsection{Selection rule}\label{selectionrule}

We now derive the photon-number selection rule from Floquet quasienergy conservation. Since quasienergies are defined modulo the driving frequency $\omega_d$, resonant tunneling can involve the exchange of an integer number of drive quanta. Moving an $N$-photon cluster from site $j$ to site $i$ changes its onsite energy by $N\Delta_{ij}$, while leaving its interaction energy $UN(N-1)/2$ unchanged. A resonant process therefore requires $N\Delta_{ij}=-K\omega_d$, with integer $K$, equivalent to $N\nu_{ij}\in\mathbb{Z}$ as given in Eq.~(2) of the main text. 

This resonance condition applies to the transfer of the entire cluster. For the intermediate state with $k$ photons on site $i$ and $N-k$ photons on site $j$, the energy detuning relative to the initial state is
\[
\delta_{k,p}
=k\Delta_{ij}-Uk(N-k)+p\omega_d,
\]
where \(k=1,\ldots,N-1\) and \(p\in\mathbb Z\). These intermediate states remain virtual when their detunings are sufficiently large compared with the corresponding hopping matrix elements. The effective transfer of an \(N\)-photon cluster requires $N$ successive single-photon hops and therefore arises at \(N\)th order in \(J\), with its amplitude generally suppressed by the detunings of the intermediate states. Thus, the selection rule identifies the resonant transport channels, while their effective hopping amplitudes depend on the virtual processes discussed in the main text.

\suppsubsection{Synthetic flux and parity constraint}\label{syntheticflux}

To clarify the synthetic-flux relation in Eq.~(4) of the main text, we first consider a closed loop in which every bond satisfies an integer single-photon resonance $p_{ij}=\nu_{ij}\in\mathbb{Z}$. The corresponding pair resonance involves $K_{ij}=2p_{ij}$ drive quanta. Using the single-photon amplitude $t_{ij}$ and Eq.~(3) of the main text, we obtain
\begin{equation}
\frac{-\mathcal{T}_{ij}}{(-t_{ij})^2}=\frac{2S_{ij}}{J_{p_{ij}}^2(\eta_{ij})}.
\end{equation}
The modulation-dependent phases cancel in this ratio, leaving a real quantity whose sign is determined by $S_{ij}$.
Taking the product around the loop then gives $\Phi_2\simeq2\Phi_1+\pi N_-^{(2)}$ (mod $2\pi$), where $N_-^{(2)}$ counts the bonds with negative $S_{ij}$. Thus, interference between virtual tunneling pathways can introduce an additional $\pi$ shift in the pair flux beyond twice the single-photon flux.

For photon-number sorting, we instead exploit half-integer bonds, where $K_{ij}=2\nu_{ij}$ is odd. Such bonds support resonant pair hopping but suppress first-order single-photon hopping. The pair flux is then 
\begin{equation}
\Phi_2\simeq
\sum_{j\to i}K_{ij}\theta_{ij}+\pi N_-^{(2)},
\label{eq:SM_phi2}
\end{equation}
while a complete single-photon loop, and hence $\Phi_1$, is absent at leading order. Since the static frequency offsets sum to zero around any closed loop, $\sum_{j\to i}\Delta_{ij}=0$, the number of half-integer bonds must be even when all other bonds have integer offsets. A triangle (three-site) ring can therefore contain two half-integer bonds and one integer bond, allowing bound pairs to circulate around the ring while single photons can tunnel resonantly only along the integer bond at leading order, as illustrated in Fig.~3 of the main text. Similarly, a square (four-site) ring can contain four half-integer bonds, suppressing first-order resonant single-photon hopping on all bonds.

\suppsubsection{Triplet localization}\label{Triplets}

The transfer of a three-photon cluster requires a third-order tunneling process that satisfies \(3\Delta_{ij}=-K\omega_d\), with integer $K$. For the sorting configuration, the half-integer bonds 1--2 and 2--3 give \(|3\Delta_{ij}|=3\omega_d/2\), so the whole-triplet tunneling is off-resonant. On bond 1--3, \(3\Delta_{ij}\) is an integer multiple of \(\omega_d\), so intact-triplet transfer is resonant but arises only at third order in \(J\). The intermediate states on this bond are detuned by at least about \(6.6J\), and the amplitude is further suppressed by the Floquet Bessel factors. On the half-integer bond 1--2, the state in which one photon leaves the triplet is detuned by only about \(1.4J\) (for \(p=-4\)). This state does not transfer the intact triplet, but it makes the triplet retention sensitive to deviations of the $|3\rangle$ level from the Kerr spectrum, as discussed in the End Matter. In the Kerr model, exact stroboscopic simulations show that the probability of retaining the triplet at site 1 remains above 0.98 for \(Jt\le2000\), far beyond the sorting time \(Jt^\ast\simeq19.6\).

\suppnote{Numerical methods and characterization of coherent sorting}

\suppsubsection{Exact Floquet numerics}\label{ExactFloquet}

We first describe the numerical methods used to obtain the closed-system dynamics and effective Floquet Hamiltonians presented in the main text. The dynamics are computed in the fixed-photon-number sectors of Eq.~(1), with Hilbert-space dimensions 3, 6, and 10 for one, two, and three photons on three sites, respectively. We integrate the diagonal evolution analytically over each time step and combine it with the hopping evolution using symmetric Strang splitting. We use 120--800 time steps per drive period, and quadrupling the number of steps changes the results by less than $10^{-3}$. 

The one-period Floquet propagator $U_F=U(T_d,0)$ determines the stroboscopic evolution through $U_F^m$, where \(T_d=2\pi/\omega_d\). The populations in Figs.~3(d)--3(f) of the main text are evaluated at $t=mT_d$, without time averaging. The open circles at $t^*$ indicate the exact target-state probabilities. For Fig. 1(c), the transferred fraction \(\overline{\langle n_2\rangle}/N\) is instead obtained from the long-time average of the stroboscopic Floquet dynamics.

To extract the effective hopping amplitudes and synthetic fluxes, we select \(d\) Floquet eigenvectors with the largest weights in a \(d\)-dimensional target subspace spanned by Fock states. After folding their quasienergies $q_\alpha$ into a common Floquet zone, we construct the des Cloizeaux Hamiltonian~\cite{desCloizeaux1960}
\begin{equation}
H_\mathrm{eff}=\left(BB^\dagger\right)^{-1/2}B\,\mathrm{diag}(q_\alpha)B^\dagger\left(BB^\dagger\right)^{-1/2},
\end{equation}
where $B$ contains the overlaps between the target Fock states and the selected Floquet eigenvectors. This construction incorporates higher-order corrections beyond the perturbative hopping amplitudes $t_{ij}$ and $\mathcal{T}_{ij}$ of the main text. For each photon-number sector supporting a closed resonant hopping loop, the corresponding synthetic flux is extracted as the phase of the gauge-invariant product of $-H_{ij}$ around the loop $1\to2\to3\to1$, as defined in the main text. 

\begin{figure}[t]
\includegraphics[width=0.75\textwidth]{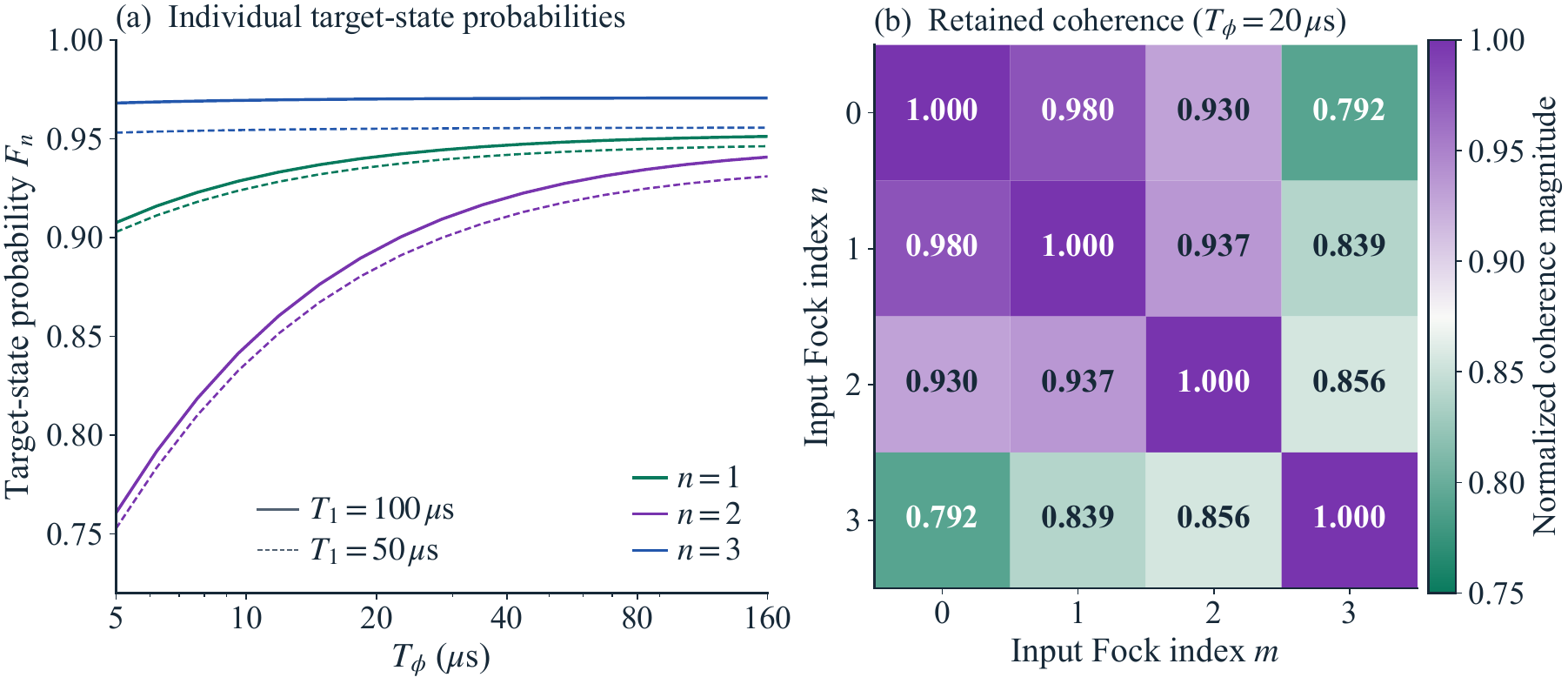}
\caption{Target-state probabilities and coherence under dissipation. (a) Individual target-state probabilities $F_n$ versus pure-dephasing time $T_\phi$ for $T_1=100~\mu$s (solid) and $50~\mu$s (dashed). (b) Normalized coherence-transfer matrix $\mathcal C_{nm}$ at $T_1=50~\mu$s and $T_\phi=20~\mu$s. All results are obtained from the full time-dependent Lindblad dynamics without postselection. Other parameters are the same as those in Fig.~\ref{fig3} of the main text.}
\label{fig:smcoh}
\end{figure}

To include dissipation, we solve the Lindblad master equation using the full time-dependent Hamiltonian, with photon-loss jump operators $\sqrt{1/T_1}\,a_j$ and pure-dephasing jump operators $\sqrt{2/T_\phi}\,n_j$ on each site. The Hilbert space includes up to three photons distributed among the three sites, giving a dimension of 20. We construct the Liouvillian propagator over one drive period and propagate it to the sorting time \(t^\ast=50T_d\). The calculations in Fig.~4(a) and Fig.~\ref{fig:smcoh} use the same Hamiltonian and Lindblad jump operators. The static-frequency robustness in Fig.~4(b) is evaluated by varying the frequency offset of one site at a time.

Finally, we describe the binary photon-number readout model used in Fig.~4(c). We assume ideal on/off detectors at all three output sites. A no-click outcome is assigned label \(k=0\), while a single click at site 3, 2, or 1 is assigned \(k=1,2,\) or \(3\), respectively. Outcomes with clicks at multiple sites are classified as inconclusive (\(k=\mathrm{inc}\)). Let $\mathcal{E}_0$ denote the quantum channel generated by the full
time-dependent Lindblad evolution up to $t^*$ and $\Pi_k$ the projector
onto the output Fock configurations associated with label $k$. For a coherent-state input with mean photon number \(\bar n=0.8\), the decoded probability for label \(k\), restricted to the input sectors \(n\leq3\), is
\begin{equation}
q_k=\sum_{n=0}^{3}p_n\,\mathrm{Tr}\!\left[\Pi_k\mathcal E_0\bigl(|n,0,0\rangle\langle n,0,0|\bigr)\right],
\quad p_n=e^{-\bar n}\frac{\bar n^n}{n!}.
\label{eq:SM_binary_decoder}
\end{equation}
The off-diagonal input coherences do not contribute to these probabilities because the dynamics are phase covariant and the detection operators are diagonal in the Fock basis. Contributions from input states with \(n\geq4\) are omitted without renormalization. Unlike the target-state probabilities \(F_n\), the decoded probabilities also include incorrect photon-number assignments. For example, a single photon remaining at site 1 is assigned label 3. The model assumes ideal detectors, which neglect finite detection efficiency and dark counts.

\suppsubsection{Coherent sorting as a quantum channel}\label{coherentsorting}

To characterize the preserved coherence in the sorting protocol, we treat the operation as a quantum channel acting on the four-dimensional input subspace spanned by \(\{|0\rangle,|1\rangle,|2\rangle,|3\rangle\}\), where \(|n\rangle\equiv|n,0,0\rangle\). 
The corresponding target states are $|\tau_0\rangle=|0,0,0\rangle$, $|\tau_1\rangle=|0,0,1\rangle$, $|\tau_2\rangle=|0,2,0\rangle$, and $|\tau_3\rangle=|3,0,0\rangle$. The ideal sorting isometry is 
\begin{equation}
V=\sum_{n=0}^3|\tau_n\rangle\langle n|.
\label{eq:SM_isometry}
\end{equation}
As in the main text, we apply local phase rotations to $\mathcal{E}_0$ to
remove the deterministic output phases determined from the closed-system
transition amplitudes, and denote the resulting phase-corrected quantum
channel by $\mathcal{E}$. These local phase rotations leave the
Fock-diagonal readout probabilities in Eq.~\eqref{eq:SM_binary_decoder} unchanged.

For an arbitrary pure input state $|\psi\rangle$, the fidelity with the ideal output $V|\psi\rangle$ is averaged over the four-dimensional input subspace using the normalized Haar measure~\cite{Pedersen2007}, 
\begin{equation}
\overline F=\int d\psi\,\langle\psi|V^\dagger\mathcal E(|\psi\rangle\langle\psi|)V|\psi\rangle. 
\label{eq:SM_Haar}
\end{equation}
Using the second moment of the Haar measure, we obtain
\begin{equation}
\overline F=\frac{L+B}{4\times5},
\label{eq:SM_Fbar_simplified}
\end{equation}
where
\[
L=\sum_{n,k=0}^3\langle\tau_k|\mathcal E(|n\rangle\langle n|)|\tau_k\rangle
\]
and
\[
B=\sum_{n,m=0}^3
\langle\tau_n|\mathcal E(|n\rangle\langle m|)|\tau_m\rangle.
\]
This expression accounts for leakage and photon loss without postselection. In particular, $L$ need not equal four. We evaluate the fidelity by propagating all 16 input operators $|n\rangle\langle m|$ through the quantum channel. The mean target-state probability is $\frac14\sum_{n=0}^3F_n$, where $F_n=\langle\tau_n|\mathcal E(|n\rangle\langle n|)|\tau_n\rangle$. For the equal-superposition input $|\psi_{\rm eq}\rangle=\frac12\sum_{n=0}^3|n\rangle$, the equal-superposition fidelity is $F_{\rm eq}=\langle\psi_{\rm eq}|V^\dagger\mathcal E(|\psi_{\rm eq}\rangle\langle\psi_{\rm eq}|)V|\psi_{\rm eq}\rangle$. All three measures include the vacuum input and are evaluated without postselection. 

To examine the preservation of individual coherences, we also define the normalized coherence-transfer magnitude
\begin{equation}
\mathcal C_{nm}=\frac{\left|\langle\tau_n|\mathcal E(|n\rangle\langle m|)|\tau_m\rangle\right|}
{\sqrt{F_nF_m}},\quad F_n=\langle\tau_n|\mathcal E(|n\rangle\langle n|)|\tau_n\rangle.
\end{equation}
The normalization separates coherence loss from reductions in the corresponding target-state probabilities. An ideal coherent sorter gives $\mathcal C_{nm}=1$ for all $n,m$. Figure~4(a) of the main text compares the mean target-state probability, Haar-averaged isometry fidelity $\overline F$, and equal-superposition fidelity $F_{\rm eq}$. Their different dependences on \(T_\phi\) show that accurate sorting of individual Fock states does not necessarily guarantee coherent mapping of their superpositions. Figure~\figpanel{fig:smcoh}{a} shows the individual target-state probabilities, while Fig.~\figpanel{fig:smcoh}{b} shows the coherence-transfer matrix under dissipation.  The strongest coherence reduction occurs between the vacuum and triplet components.

This enhanced sensitivity to dephasing follows from the photon-number dependence of the dephasing rate. For two Fock configurations ${\bf n}=(n_1,n_2,n_3)$ and ${\bf m}=(m_1,m_2,m_3)$, the pure-dephasing contribution to the density matrix is 
\begin{equation}
\left.\frac{d}{dt}\rho_{{\bf n},{\bf m}}\right|_\phi
=-\frac{1}{T_\phi}\sum_j(n_j-m_j)^2\rho_{{\bf n},{\bf m}}.
\label{eq:SM_rhonm}
\end{equation}
For a coherence between the vacuum and a triplet localized at one site, this gives a decay factor $\mathrm{exp}(-9t/T_\phi)$. At the sorting time, the corresponding estimate agrees closely with the normalized coherence obtained from the full Lindblad simulations.

\suppnote{Photon-number-dependent chirality at integer resonances}\label{integerchirality}

The synthetic-flux relation in Eq.~(4) of the main text also allows single photons and bound pairs to exhibit opposite directional transport in an integer-resonant ring. We consider nominal static frequencies \(\epsilon_j^{(0)}=-(j-1)\omega_d\), for which all three bonds support resonant single-photon hopping at leading order, with resonance orders \(p_{ij}=(1,1,-2)\) along the path \(1\to2\to3\to1\). As in Supplementary Note~\ref{operatingpoint}, we use \(\omega_d=16J\) and \(U=-36.7J\). With site 1 unmodulated, we choose \(A_2/\omega_d=1.37\), \(\varphi_2=-0.9\pi\), \(A_3/\omega_d=2.32\), and \(\varphi_3=0.68\pi\), such that one bond acquires a negative pair-hopping prefactor. The static frequencies (after Stark-shift compensation) used in the full dynamics are \((\epsilon_1,\epsilon_2,\epsilon_3)/J=(0.004,-16,-32)\). The effective fluxes extracted from the exact Floquet Hamiltonians are \(\Phi_1\simeq0.24\pi\) and \(\Phi_2\simeq-0.33\pi\). The leading-order relation in Eq.~(4) of the main text gives \(\Phi_2\simeq-0.54\pi\), with the quantitative difference arising from higher-order Floquet processes.

\begin{figure}[t]
\includegraphics[width=0.75\textwidth]{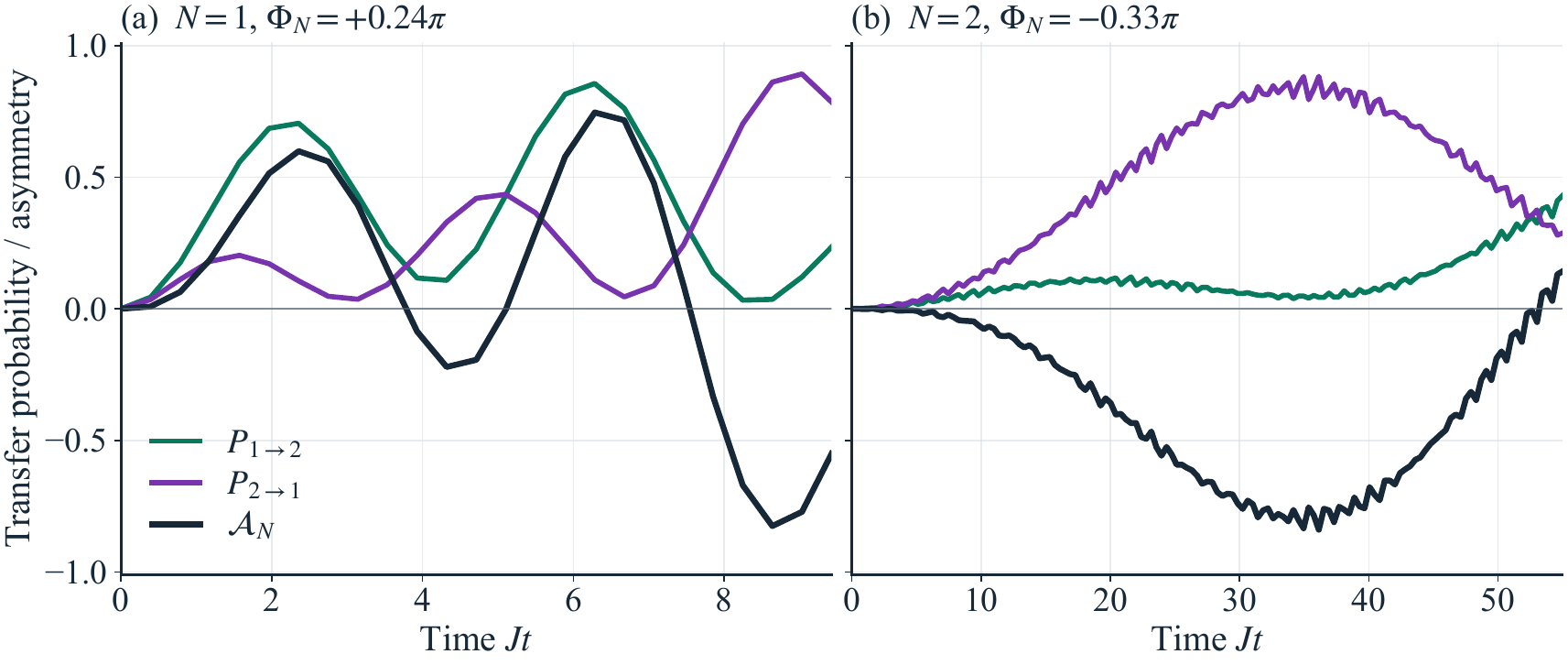}
\caption{Photon-number-dependent directional transport at integer resonances. Stroboscopic transition probabilities for transport from site 1 to site 2 and in the reverse direction, together with their difference \(\mathcal A_N(t)\), for (a) a single photon and (b) a bound pair. The opposite transport asymmetries reflect the different synthetic fluxes experienced by the two photon-number sectors. Both panels show closed-system dynamics with the parameters given in Supplementary Note~\ref{integerchirality}.}
\label{fig:smchirality}
\end{figure}

To characterize the resulting directional transport, we define the transport-probability asymmetry
\begin{equation}
\mathcal A_N(t)=\left|\langle0,N,0|U(t)|N,0,0\rangle\right|^2
-\left|\langle N,0,0|U(t)|0,N,0\rangle\right|^2,
\end{equation}
where $U(t)$ is the time-evolution operator of the full Hamiltonian. For a static three-state effective Hamiltonian $H_{\mathrm{eff}}^{(N)}$, the short-time expansion gives
\begin{equation}
\mathcal A_N(t)=2t^3\operatorname{Im}\!\left[
 (H_{\mathrm{eff}}^{(N)})_{21}^*
 (H_{\mathrm{eff}}^{(N)})_{23}
 (H_{\mathrm{eff}}^{(N)})_{31}\right]+O(t^5).
\end{equation}
This expression relates the initial transport asymmetry to the gauge-invariant loop product and hence the synthetic flux. 
Figure~\ref{fig:smchirality} shows the corresponding stroboscopic dynamics obtained from the full Floquet propagator. The single-photon and bound-pair sectors exhibit opposite transport asymmetries, consistent with their opposite effective fluxes. The pair dynamics occurs on a longer timescale because of its weaker effective hopping amplitude.

\suppnote{Sorter operating points and photon-number-selective control}

\suppsubsection{Operating point of the photon-number sorter}\label{operatingpoint}

In this section, we provide the operating parameters for the three-site photon-number sorter shown in Fig.~3 of the main text. We take \(\omega_d=16J\) and \(U=-36.7J\), corresponding to \(J/2\pi=6\,\mathrm{MHz}\), \(U/2\pi\simeq-220\,\mathrm{MHz}\), and \(\omega_d/2\pi=96\,\mathrm{MHz}\).
The nominal site frequencies are \(\left(\epsilon_1^{(0)},\epsilon_2^{(0)},\epsilon_3^{(0)}\right)=(0,-\omega_d/2,-\omega_d)\). Site 1 is unmodulated, and the modulation parameters are \(A_2/\omega_d=2.247\), \(\varphi_2=-0.685\pi\), \(A_3/\omega_d=2.806\), and \(\varphi_3=-0.054\pi\). The Stark-corrected static frequencies are \((\epsilon_1,\epsilon_2,\epsilon_3)/J=(0.009,-8.000,-16.009)\).

These parameters yield effective pair-hopping amplitudes \((|\mathcal T_{12}|,|\mathcal T_{23}|,|\mathcal T_{31}|)\simeq(0.070,0.046,0.046)J\), a pair flux \(\Phi_2\simeq0.52\pi\), and a single-photon hopping amplitude \(|t_{13}|\simeq0.41J\). We obtain this operating point by maximizing the minimum target-state probability among the three nonvacuum inputs, using the exact Floquet dynamics and optimizing over the modulation amplitudes, phases, and sorting time. The resulting sorting time is \(t^\ast=50T_d\simeq19.6/J\). Since site 1 is unmodulated, the magnitude of the leading-order single-photon hopping along bond 1--3 depends only on $A_3$. Therefore, the modulation phases primarily control the pair flux, with only weak effects on single-photon populations through off-resonant processes.

At the sorting time, the dominant pair-sorting errors arise from configurations in which the two photons occupy different sites, particularly \(|1,0,1\rangle\) and \(|1,1,0\rangle\). The population of incorrectly routed intact pairs is much smaller.

\suppsubsection{Reverse transfer and photon-number-selective phases}\label{reverse}

The hopping amplitudes in Eq.~(1) of the main text are real, so the Hamiltonian is real and symmetric in the Fock basis at all times. Replacing $\varphi_j\to-\varphi_j$ gives $H(t)\to H(-t)$, and the propagator over a stroboscopic sorting time $t^*=mT_d$ becomes the transpose $U^{T}$ of the original propagator $U$. The transfer probability from a target state back to the input state therefore equals the forward probability. For the sequence $U^{T}DU$, where $D$ applies the local phases $e^{i\theta_jn_j}$, the probabilities of returning to $|n,0,0\rangle$ are $0.92$, $0.92$, and $0.97$ for $n=1,2,3$ when averaged over the phases $\theta_j$. They vary between $0.84$ and $1.00$ with $\theta_j$, which reflects interference with the residual error components. The return amplitude is $\langle n,0,0|U^{T}DU|n,0,0\rangle=\sum_{\mathbf m}U_{\mathbf m,n}^{2}e^{i\boldsymbol\theta\cdot\mathbf m}$, where $U_{\mathbf m,n}$ is the amplitude to reach the configuration $\mathbf m$ from $|n,0,0\rangle$. The dominant term acquires the programmed phase plus a calibratable offset. The residual paths produce phase-dependent leakage and a small coherent phase error, which stays below $0.05$~rad for one and two photons and below $0.02$~rad for three. The sequence is therefore an approximate photon-number-selective phase gate, and the return probabilities above should not be read as a gate fidelity.

\suppsubsection{Alternative operating points}\label{altpoints}

The operating point of Fig.~3 of the main text is one of several local optima of the same Kerr ring. We write the static frequencies as $(\epsilon_1,\epsilon_2,\epsilon_3)=(0,-\omega_d/2+\delta\epsilon_2,-\omega_d+\delta\epsilon_3)$ and keep $\omega_d=16J$ and $U=-36.7J$. A reoptimized flux-based point with $(A_2,A_3)/\omega_d=(2.302,2.699)$, $(\varphi_2,\varphi_3)/\pi=(0.140,0.789)$, and $(\delta\epsilon_2,\delta\epsilon_3)/J=(-0.013,-0.024)$ gives $F_{1,2,3}=(0.983,0.964,0.989)$ after 45 drive periods. The three pair-site energies remain resonant, the pair flux is $\Phi_2\simeq0.48\pi$, and the Haar-averaged isometry fidelity is $0.984$ in the closed system and $0.899$ for $T_1=50~\mu$s and $T_\phi=20~\mu$s.

A faster point with $(A_2,A_3)/\omega_d=(2.795,2.893)$, $(\varphi_2,\varphi_3)/\pi=(-0.593,-0.785)$, and $(\delta\epsilon_2,\delta\epsilon_3)/J=(0.061,-0.150)$ gives $F_{1,2,3}=(0.983,0.963,0.989)$ after 30 drive periods, or $0.31~\mu$s. Its Haar-averaged isometry fidelity is $0.984$ in the closed system and $0.926$ with the same dissipation, and $F_2$ stays above $0.9$ for site-2 offsets within $\pm0.035J$. At this point the effective pair energy of site 3 is shifted by about $0.5J$ relative to sites 1 and 2, and the pair-hopping amplitude $|\mathcal T_{12}|\simeq0.13J$ dominates. The pair therefore undergoes an approximately reciprocal two-site exchange, with transfer probabilities of $0.963$ and $0.917$ in the two directions. The synthetic flux is thus the origin of the directional pair transfer in the main text and is not required for sorting itself.

\suppnote{Scope of the effective model}\label{Scope}

The effective pair-hopping amplitude in Eq.~(3) of the main text is obtained by eliminating virtual intermediate states to second order in \(J\), as described in Supplementary Note~\ref{boundpair}. This approximation requires the intermediate Floquet states to remain sufficiently far from resonance. Higher-order corrections become particularly important near resonant intermediate states or destructive-interference points, where the second-order hopping amplitude vanishes. Consequently, the synthetic-flux relation in Eq.~(4) of the main text describes the leading-order effective phase and may differ quantitatively from the exact Floquet result. The numerical results reported in the main text are calculated using the full time-dependent Kerr Hamiltonian.

The model assumes sinusoidal modulation of the resonator frequencies, with constant Kerr nonlinearity \(U\) and hopping amplitude \(J\). In a flux-tunable superconducting circuit, the transition frequencies, anharmonicities, and coupling matrix elements may all depend on the applied flux~\cite{didier2018analytical}. Moreover, a sinusoidal flux modulation does not generally produce a purely sinusoidal modulation of the transition frequency~\cite{didier2018analytical,zhou2021rapid}. Therefore, quantitative modeling of a specific circuit requires accounting for these device-dependent effects. The Kerr description itself is less restrictive than it may appear. Configurations with at most two excitations per site involve only the first anharmonicity, which defines $U$, up to a small correction to the $\sqrt2$ matrix element. The single-photon and pair sectors contain no other configurations, and the $|3\rangle$ level enters only in the three-excitation sector. Its transition energy affects the predicted triplet retention even though the triplet moves little.

\end{document}